\documentclass[aps,floatfix,prd,nofootinbib,superscriptaddress,reprint,showpacs,10pt,preprintnumbers,longbibliography]{revtex4-1}
\usepackage[utf8]{inputenc}
\usepackage{graphicx}
\usepackage{float}
\usepackage{amsmath}
\usepackage{amssymb}
\usepackage{mathtools}
\usepackage{siunitx}
\usepackage{amsfonts}
\usepackage{dsfont}
\usepackage{array}
\usepackage{bm}
\usepackage{mathrsfs}
\usepackage{pifont}
\usepackage{multirow}
\usepackage{upgreek}
\usepackage[dvipsnames]{xcolor}
\usepackage[pdftex,
  pdftitle={Put PDF title here},
  pdfauthor={Put ODF authors here},
  bookmarks,
  colorlinks,
  linkcolor=myblue,
  citecolor=mymagenta,
  menucolor=black,
  urlcolor=myblue,
  plainpages=false,
  pdfpagelabels,
  hypertexnames=false]{hyperref}
\usepackage{verbatim}
\usepackage{slashed}
\usepackage{cleveref}
\usepackage{ucs}
\usepackage{subfigure}

\newcommand{\Shift}{\mathcal S_\mathrm{1s}}
\newcommand{\tShift}{\tilde{\mathcal{S}}_\mathrm{1s}}

\definecolor{mymagenta}{RGB}{200, 0, 100}
\definecolor{myblue}{RGB}{45, 48, 146}

\graphicspath{{plots/}}

\begin{document}
\title{$O(a)$ improvement in the Hamiltonian formulation of the Schwinger model
  with staggered fermions}
\author{Paul Ludwig}
\affiliation{Helmholtz-Institut für Strahlen- und Kernphysik, University of Bonn, Nussallee 14-16, 53115 Bonn, Germany}
\affiliation{Bethe Center for Theoretical Physics, University of Bonn, Nussallee 12, 53115 Bonn, Germany}
\author{Carsten Urbach}
\affiliation{Helmholtz-Institut für Strahlen- und Kernphysik, University of Bonn, Nussallee 14-16, 53115 Bonn, Germany}
\affiliation{Bethe Center for Theoretical Physics, University of Bonn, Nussallee 12, 53115 Bonn, Germany}
\date{\today}
\begin{abstract}
  Based on the Symanzik effective Hamiltonian, we show that simulations
  in the Hamiltonian formulation of the 
  Schwinger model with staggered fermions are $O(a)$ improved if the
  shifted bare fermion mass of Ref.~\cite{Dempsey:2022nys} is used
  combined with periodic boundary conditions. We discuss the
  improvement for observables including the staggered condensate, the
  pion decay constant, and the axial Ward identity. We also give an
  argument for why the open boundary counterpart can be improved by
  using an effective system size. In addition we present numerical
  evidence for our theoretical statements.
\end{abstract}

\maketitle

\section{Introduction}

Non-perturbative treatment of lattice quantum field theories in the
Hamiltonian formalism has created renewed interest in particular in
the last few years due to significant improvements in tensor network,
quantum computing methodology, and machine learning. With the goal to
be able to investigate quantum chromodynamics (QCD), the theory of the
strong interaction, at some point not too far in the future, lower
dimensional toy models are studied to further develop the tools.

Besides advances on the algorithmic and machine level, it is equally
important to make progress on the lattice field theory level, like for
instance the improvement of lattice Hamiltonians for reducing or
avoiding leading order lattice artefacts, and, thereby, allowing for
faster convergence towards the continuum limit. The Symanzik effective
Hamiltonian~\cite{Steffens:2026sym,Urbach:2026tm} based on the
developments by Symanzik and others for the Lagrangian
formalism~\cite{Symanzik:1981hc,Symanzik:1983dc,Symanzik:1983gh} ought
to be a powerful tool for this purpose. 

The so-called Schwinger
model~\cite{Schwinger:1962tp,Lowenstein:1971fc,Coleman:1975pw,Coleman:1976uz}
represents one frequently used toy model, because it is defined in one
spatial dimension, it features a U(1) local gauge symmetry, it shares
many properties with QCD, and analytical results are available due to
its super-renormalisability. Early on publications include
Refs~\cite{Byrnes:2002nv,Banuls:2013jaa,Martinez:2016yna} with recent
reviews in Refs.~\cite{Banuls:2019bmf,PintoBarros:2025jft}. Precision
studies of the continuum extrapolation can be found for instance in
Refs.~\cite{Dempsey:2025wia,ArguelloCruz:2024xzi,Barata:2026ywa}, and
discretisation effects and improved Hamiltonians have been
investigated in
Refs.~\cite{Angelides:2023bme,Schwagerl:2025dsj,Gustafson:2023aai}.

In this paper we will build on results derived in
Ref.~\cite{Dempsey:2022nys} for an (irrelevant) additive mass
renormalisation in the lattice Schwinger model with staggered
fermions, and the symmetries discussed in
Ref.~\cite{Catterall:2025sym}, and show that there are no lattice
artefacts of linear order in the lattice spacing if the bare quark
mass is defined by subtracting the aforementioned additive shift when
working with periodic boundary conditions. The
proof relies on a spurionic shift symmetry of the
theory~\cite{Catterall:2025sym}, similar to the symmetry arguments
used in Ref.~\cite{Urbach:2026tm} to prove automatic $O(a)$
improvement for Wilson twisted mass fermions in the Hamiltonian
formulation. Interestingly, when open boundary conditions are used
$O(a)$ improvement can be rescued by a simple redefinition of the line
of constant physics. This result explains the empirical finding in
Ref.~\cite{Dempsey:2022nys} and elsewhere that lattice artefacts are
greatly reduced when using the shifted bare quark mass.
We provide additional numerical evidence for this $O(a)$ improvement
based on DMRG numerical experiments.

\section{Lattice Hamiltonian}

In this section we define the lattice Hamiltonian of the Schwinger
model with staggered quarks, and recall results from
Refs.~\cite{Dempsey:2022nys,Catterall:2025sym} relevant for the next
section.

The Schwinger model represents quantum electrodynamics with a U(1)
compact gauge field and $N_f$ flavours of fermionic matter fields in
one spatial dimension. We consider a one-dimensional lattice with an
even number of $N$ sites. The sites are numbered with $n$, and we
adopt periodic boundary conditions, i.e. $n\in\mathbb{Z}_N$. For
$N_f=1$, we have one single-component fermion field $\chi_n$ per site
$n$. The gauge degrees of freedom are represented by gauge fields
$U_n=\exp(i\varphi_n)$ connecting the sites $n$ and $n+1$. The
role of canonical momenta take the electric field operators $L_n$
with
\begin{equation}
  \label{eq:commutator}
  [L_n, U_m] = \delta_{nm} U_n\,,\ [L_n, U_m^\dagger] = -\delta_{nm} U^\dagger_n\,,
\end{equation}
as commutation relations. The corresponding Kogut-Susskind
Hamiltonian~\cite{Kogut:1974ag,Susskind:1976jm} reads
\begin{equation}
  H(g^2, m_q, \theta)\ =\ c_0\left(H_E + H_\mathrm{kin} + H_M\right)
\end{equation}
with, following Refs.~\cite{Dempsey:2022nys,Crippa:2024cqr},
\begin{equation}
  \begin{split}
    H_E &= \frac{g^2a}{2}\sum_n\left( L_n + \frac{\theta}{2\pi}\right)^2\,,\\
    H_M &= m_q\sum_n (-1)^n\chi_n^\dagger\chi^{~}_n\,,\\
    H_\mathrm{kin} &= -\frac{i}{2a}\sum_n\left(\chi_n^\dagger
    U^{~}_n\chi^{~}_{n+1} - \chi^\dagger_{n+1}U_n^\dagger\chi^{~}_n\right)\,.\\
  \end{split}
\end{equation}
Physical states are further constrained by Gauss' law, which reads
\begin{equation}
  L_n - L_{n-1} = Q_n\,,
\end{equation}
with the staggered background charge
\begin{equation}
  Q_n = \chi^\dagger_n\chi_n - \frac{1}{2}(1+(-1)^{n+1})\,.
\end{equation}
Since we are working with periodic boundary conditions, we have
$\sum_n Q_n = 0$. $g$ is the bare gauge coupling, $\theta$ is the bare
vacuum angle, and $m_q$ the bare fermion mass. The spatial lattice
spacing is denoted by $a$.

Since time and space are treated anisotropically in the Hamiltonian
formulation, there is an overall factor $c_0$ multiplying the whole
Hamiltonian. In contrast to three spatial
dimensions~\cite{Urbach:2026tm}, in the Schwinger model there is only
a single parameter, because there is no magnetic term in one spatial
dimension: in the Schwinger model the second parameter can be absorbed
in a redefinition of $m_q$ and $g^2$. Therefore, $c_0$ can be absorbed
in the time unit. $c_0$ could nevertheless be tuned using a dispersion
relation. 

There is an important one-site translation symmetry the lattice
Hamiltonian obeys, see also Ref.~\cite{Catterall:2025sym}. Denoting it
by $\Shift$, it acts as follows 
\begin{equation}
  \begin{split}
    \Shift\,\chi_n\,\Shift^{-1}&=\chi_{n+1}\,,\\
    \Shift\,U_n\,\Shift^{-1}&=U_{n+1}\,,\\
    \Shift\,L_n\,\Shift^{-1}&=L_{n+1}+s_n\,,
    \label{eq:shift}
  \end{split}
\end{equation}
with
\begin{equation}
  s_n=\frac12\big(1+(-1)^n\big)\in\{0,1\}\,.
\end{equation}
One can check that the background charge transforms
\begin{equation}
  \Shift Q_n\Shift^{-1}=Q_{n+1}+(-1)^n\,,
\end{equation}
as required for a covariant Gauss' law. In other words, $\Shift$
preserves the physical subspace. The three terms in the Hamiltonian
transform as follows under $\Shift$: the kinetic term $H_\mathrm{kin}$
is invariant due to periodic boundary conditions. The mass term $H_M$
transforms as
\begin{equation}
  \Shift H_M\Shift^{-1}=m_q\sum_n(-1)^n\chi^\dagger_{n+1}\chi_{n+1}=-H_M\,.
\end{equation}
Finally, the electric part $H_E$. Starting for fixed $n$, we have
\begin{equation}
  \begin{split}
    \Shift\left(L_n + \frac{\theta}{2\pi}\right)\Shift^{-1} &= L_{n+1} + s_n +
    \frac{\theta}{2\pi}\,,\\
    &= L_{n+1} + \frac12\big(1+(-1)^n\big) + \frac{\theta}{2\pi}\,.
  \end{split}
\end{equation}
This can be written as
\begin{equation}
  \Shift\left(L_n + \frac{\theta}{2\pi}\right)\Shift^{-1} = L_{n+1} +
  \frac{\theta + \pi}{2\pi} + \frac{1}{2}(-1)^n
\end{equation}
by writing $1/2=\pi/(2\pi)$. Therefore,
\begin{equation}
  \begin{split}
    \Shift\Big[&\sum_n\big(L_n+\frac{\theta}{2\pi}\big)^2\Big]\Shift^{-1}\\
    &= \sum_n \left(L_n + \frac{\theta + \pi}{2\pi}\right)^2 - \sum_n(-1)^n L_n + \frac{N}{4}\,.
  \end{split}
\end{equation}
The alternating sign in the term linear in $L_n$ allows one to write
using Gauss' law
\begin{equation}
  \begin{split}
    \sum_n(-1)^n L_n &= \frac{1}{2}\sum_n(-1)^n(L_n - L_{n-1})\\
    &=\frac{1}{2}\sum_n(-1)^n Q_n\\
    &= \frac{1}{2}\Sigma + \frac{N}{4}\,.\\
  \end{split}
\end{equation}
with the staggered condensate
\begin{equation}
  \Sigma = \sum_n(-1)^n\chi_n^\dagger\chi^{~}_n\,,
\end{equation}
Thus, we obtain for the full Hamiltonian
\begin{equation}
  \label{eq:SH}
  \Shift H(g^2, m_q, \theta) \Shift^{-1} = H\left(g^2, -m_q-\frac{g^2
    a}{4}, \theta + \pi\right)\,.
\end{equation}
Now, define the shifted fermion mass $\hat m$
\begin{equation}
  \label{eq:hatm}
  \hat m = m_q + \frac{g^2 a}{8}
\end{equation}
and recast the mass dependence in $H$ to $\hat m$, i.e.
\begin{equation}
  H(\hat m, \theta) \equiv H(m_q = \hat m - \frac{g^2 a}{8}, \theta)
\end{equation}
to re-obtain the main result of Ref.~\cite{Dempsey:2022nys}
\begin{equation}
  \label{eq:spurious}
  \begin{split}
    \Shift H(g^2, \hat m, \theta) \Shift^{-1} &= H(g^2,-\hat m +
    \frac{g^2a}{8}-\frac{g^2a}{4}, \theta+\pi)\\
    &= H(g^2,-\hat m, \theta +  \pi)\,.\\
  \end{split}
\end{equation}
This spurionic transformation is reminiscent of the spurionic
transformation used in Ref.~\cite{Urbach:2026tm} for proving automatic
$O(a)$ improvement for the Hamiltonian of Wilson twisted mass fermions
at maximal twist. In the very same way \cref{eq:spurious} will be used
for staggered fermions in the Schwinger model. We can turn $\Shift$
into a spurionic symmetry by combining it with
\begin{equation}
  (\hat m,\theta)\to(-\hat m,\theta-\pi)\,.
\end{equation}
The combined transformation will be denoted as $\tShift$, and in
particular the mass $\hat m$ is treated as a spurion field. For a
similar treatment in another context see
Ref.~\cite{Catterall:2026ovl}. 

\section{Effective Hamiltonian}

Following Refs.~\cite{Steffens:2026sym,Urbach:2026tm}, we write the
Symanzik effective Hamiltonian as
\begin{equation}
  \label{eq:Heff}
  \begin{split}
    H_{\rm eff}&=\sum_{k\ge 0}a^k H_k\,,\\
    H_k&=\sum_i c_{k,i}\,\int \mathrm{d} x\,\mathcal
    O_{k,i}(\mathbf x)\,.\\
  \end{split}
\end{equation}
The densities
$\mathcal O_{k,i}$ are Hermitian, local, gauge invariant and of mass
dimension $d_m=2+k$. They are built from the continuum fermion fields,
spatial covariant derivatives, $\mathbf E$, and they include
monomials in the bare mass $\hat m$ and bare angle $\theta$. The coefficients
$c_{k,i}$ are real due to the hermiticity of the densities, and depend
on $g^2$ and possibly $\log a$. The coupling is dimensionful in $d=1$
spatial dimension, it has mass dimension $[g^2]=2$. 

In the continuum, the staggered fermion fields give rise to a
two-component Dirac field. We use $\gamma^0=\beta=\sigma_3$,
$\gamma^1=i\sigma_2$, and $\gamma_5=\gamma^0\gamma^1=\alpha=\sigma_1$,
and write
\begin{equation}
  H_0=\int \mathrm{d}x\left[\psi^\dagger(-i\alpha
    D+m\beta)\psi+\frac{\mathcal E^2}{2g^2}\right]\,,
  \label{eq:H0}
\end{equation}
with
\begin{equation}
\mathcal E\equiv g\Big(E+\frac{g\theta}{2\pi}\Big)\,,  
\end{equation}
and covariant derivative $D=\partial-igA$. We identify the continuum
electric field $E$ with $gL$. $\mathcal E$ has mass dimension
$[\mathcal E]=2$ as well.

Coming back to $\Shift$, it represents the lattice realisation of
the anomalous $\mathbb{Z}_2$ axial symmetry. In the continuum $\Shift$
acts as a translation by $a$ combined with a discrete axial rotation
of the continuum fermion field
\begin{equation}
  \psi\ \to\ e^{i\pi\gamma_5/2}\psi\,.
\end{equation}
Consequently, it changes the sign of both $\bar\psi\psi$ and
$\bar\psi\, i\gamma_5\psi$ and shifts $\theta\to\theta+\pi$ due to the
anomaly. From now on we will assume that we can identify the
low-energy lattice Hilbert space with the continuum Fock space
covariant under $\Shift$.

Under this assumption, we can now relate the lattice mass $m_q$ to the
continuum mass $m$, because if $m_q=f(m)$ we must have
\begin{equation}
  f(-m) = -f(m) - \frac{g^2a}{4}
\end{equation}
in order to reproduce the continuum $\mathbb{Z}_2$ map
$(m,\theta)\to(-m,\theta+\pi)$. With a function $h(m)$ odd in $m$, the
solution is
\begin{equation}
  f(m) = -\frac{g^2a}{8} + h(m)\,,
\end{equation}
since
\begin{equation}
  f(-m) = -\frac{g^2a}{8} - h(m) = -f(m) - \frac{g^2a}{4}\,.
\end{equation}
Now, with
\begin{equation}
  f(0) = -f(0) - \frac{g^2a}{4}\ \Leftrightarrow\ f(0) = -\frac{g^2a}{8}
\end{equation}
Hence $m=0$, the fixpoint of the continuum $\mathbb{Z}_2$
transformation mapping $m\to -m$, corresponds to $m_q = -g^2a/8$.
This must be the 
case to all orders in $g^2$, $a$ and also non-perturbatively because
it follows from the identity \cref{eq:SH}. There must not be any other
additive renormalisation of the mass. We remark that for $N_f$
flavours of staggered fermions $f(0)$ acquires a factor $N_f$, so the
more general result reads~\cite{Dempsey:2022nys}
\begin{equation}
  f(0) = -N_f\frac{g^2a}{8}\,.
\end{equation}

In addition we can already conclude for the multiplicative
renormalisation of the mass: it is free of $O(a)$ terms because
$(am)^{2n+1}, n\in\mathbb{N}_0$ must not appear since $h$ is odd in
$m$, and the theory depends on $g^2$ only. Hence
\begin{equation}
  Z_m = 1 + O(g^2a^2) + O(a^2 m^2)
\end{equation}
up to possible $\log(ga)$ factors.
Charge conjugation $C$ and parity $P$ both map
$(m,\theta)\to(m,-\theta)$~\cite{Catterall:2025sym}, 
while time reversal $T$ leaves $(m,\theta)$
invariant. Therefore, CPT is an exact
(anti-unitary) symmetry for all $m$ and $\theta$. In line with
$\Shift$, which is identified with the continuum axial $\mathbb{Z}_2$,
we assume that the continuum images of C, P, T are continuum C, P,
T like in Refs~\cite{Banks:1975gq,Dempsey:2022nys,Catterall:2025sym}. 

This result implies that the massless lattice theory is defined by
$\hat m=0$. For this reason, it is instructive to extend the axial
Ward identity derived in Ref.~\cite{Chatterjee:2024gje} to the massive
case and $\theta\neq0$. In our notation, the lattice anomaly equation
for $m_q=0, \theta=0$ from Ref.~\cite{Chatterjee:2024gje} reads
\begin{equation}
  \label{eq:masslessQdot}
  \dot{Q}_5^\mathrm{lat} = -\frac{g^2a}{2}\sum_n\{L_n,J_n\}
\end{equation}
with
\begin{equation}
  J_n = -i(\chi_n^\dagger U^{~}_n\chi^{~}_{n+1} -\chi_{n+1}^\dagger U^\dagger_n\chi^{~}_{n})\,,
\end{equation}
and the lattice axial charge
\begin{equation}
  Q_5^\mathrm{lat} = \sum_n K_n\,,
\end{equation}
with
\begin{equation}
  K_n = \chi_n^\dagger U^{~}_n\chi^{~}_{n+1} +\chi_{n+1}^\dagger U^\dagger_n\chi^{~}_{n}\,.
\end{equation}
For $m_q\neq 0$ and $\theta\neq0$ this becomes
\begin{equation}
  \label{eq:naiveQdot}
  \dot{Q}_5^\mathrm{lat} = -2m_qP^\mathrm{lat}-\frac{g^2a}{2}\sum_n\{L_n+\frac{\theta}{2\pi},J_n\}\,,
\end{equation}
with
\begin{equation}
  P^\mathrm{lat} = \sum_n(-1)^n J_n\,.
\end{equation}
Decompose $L_n$ using Gauss' law
\begin{equation}
  L_n+\frac{\theta}{2\pi}=\Lambda_n+\frac12\big(n_n-\frac12\big)+\frac14(-1)^n\,,
\end{equation}
with
\begin{equation}
  \Lambda_n = \frac{1}{2}(L_{n-1}+L_n) + \frac{\theta}{2\pi}\,,\quad n_n = \chi_n^\dagger\chi_n^{~}\,.
\end{equation}
Inserting this into \cref{eq:naiveQdot} leads to
\begin{equation}
  \label{eq:Qdot}
  \dot{Q}_5^\mathrm{lat}=-2\,\hat m\,P^\mathrm{lat}
  -\frac{g^2a}{2}\sum_n\{\Lambda_n,J_n\}
  -\frac{g^2a}{4}\sum_n\big\{n_n-\frac12,J_n\big\} \,.
\end{equation}
The right hand side of \cref{eq:Qdot} contains the term proportional
to $\hat m$ explicitly breaking the conservation of the axial current,
the anomaly in the second term in $\Lambda$ since $\langle
J_n\rangle_0=-2/\pi$, and $O(a^2)$ lattice artefacts.
Here, $\langle\ .\ \rangle_0$ denotes the expectation value in the
free massless theory. 

This is fully consistent with the spurionic symmetry $\tShift$:
$Q_5^\mathrm{lat}$ is even under $\Shift$, while $P^\mathrm{lat}$ is
odd. Therefore, $P^\mathrm{lat}$ must come with a factor $\hat m$,
which changes sign under $\tShift$.

\section{$O(a)$ Improvement}

\subsection{Improved Hamiltonian}

Analogously to Ref.~\cite{Urbach:2026tm}, 
we denote with $\chi(\mathcal O)$ the $\tShift$-sign of $\mathcal O$, and with
$\Theta(\mathcal O)$ its CPT-sign. The building blocks and their signs are
compiled in \cref{tab:blocks}.

\begin{table}[h]
  \centering
  \begin{tabular*}{\linewidth}{@{\extracolsep{\fill}}lcccc}
    \hline
    & $d_m$ & $\chi$ & $\Theta$ & $\chi\,(-1)^{d_m}$ vs.\ $\Theta$\\
    \hline\hline
    $\Bigl.\Bigr.\bar\psi\psi,\ \bar\psi i\gamma_5\psi$ & 1 & $-1$ & $+1$ & equal\\
    $\bar\psi\gamma^\mu\psi$ & 1 & $+1$ & $-1$ & equal\\
    $D_1$ & 1 & $+1$ & $-1$ & equal\\
    $\mathcal E$ & 2 & $+1$ & $+1$ & equal\\
    $\hat m$ & 1 & $-1$ & $+1$ & equal\\
    $g^2$ & 2 & $+1$ & $+1$ & equal\\
    $a$ & $-1$ & $+1$ & $+1$ & opposite\\
    \hline
  \end{tabular*}
  \caption{Building blocks of $H_\mathrm{eff}$ in $d=1$ and their
    signs under $\tShift$ and $\Theta$.} 
  \label{tab:blocks}
\end{table}

The continuum field $\mathcal{E}/g=E+g\theta/(2\pi)$ is actually even
under $\tShift$, up to a shift by $a$, as can be derived similarly to
the one of the lattice $L_n$. In the following the $\theta$-dependence
enters only through $\mathcal E$, which is covariant under $\tShift$.
Actually, all building blocks apart from $a$ have the property
\begin{equation}
  \label{eq:chi}
  (-1)^{d_m(\mathcal{O})} \chi(\mathcal{O}) = \Theta(\mathcal{O})
\end{equation}
Since CPT is an exact symmetry, it must be obeyed by all terms in the
effective Hamiltonian. Any $\mathcal{O}_{k,i}$ in $H_k$ with $k$ odd
has odd $d_m$, and thus, $\chi(\mathcal{O}_{k,i})=(-1)^k=-1$.  

Now the argument is very similar to the one for the mass average for
the twisted mass case~\cite{Urbach:2026tm}, just without the spurionic
dependence on the Wilson parameter: use the relation \cref{eq:spurious}
and denote with $\chi_\mathcal{S}$ the sign under $\Shift$ 
and $\chi_{\hat m}=(-1)^{n_{\hat m}}$ the corresponding sign under
$\hat m\to-\hat m$ with $n_{\hat m}$ the factors of $\hat m$ in the
monomial. Using the left hand side of \cref{eq:spurious} maps 
\begin{equation}
  c_{k,i}\mathcal{O}_{k,i}(\hat m) \to c_{k,i}\chi_{\mathcal S}(\mathcal{O}_{k,i})\mathcal{O}_{k,i}(\hat m)\,,
\end{equation}
while from the right hand side one obtains
\begin{equation}
c_{k,i}\chi_{\mathcal S}(\mathcal{O}_{k,i})\mathcal{O}_{k,i}(\hat m)=
c_{k,i}\chi_{\hat m}(\mathcal{O}_{k,i})\mathcal{O}_{k,i}(\hat m)\,. 
\end{equation}
From this one concludes
$\chi_{\mathcal S}(\mathcal{O}_{k,i})=\chi_{\hat m}(\mathcal{O}_{k,i})$ and obtains the
relation 
\begin{equation}
  (-1)^k = \chi(\mathcal{O}_{k,i}) = \chi_{\mathcal S}(\mathcal{O}_{k,i})
  \chi_{\hat m}(\mathcal{O}_{k,i}) = +1\,. 
\end{equation}
Therefore, for $k$ odd $H_k=0$ for all values of $\theta$ and
$\hat m$, and independently of the value of $N_f$. The implication of
this result is the fact that the spectrum of $H$ obtained in the
Schwinger model with staggered fermions and periodic boundary
conditions is $O(a)$ improved when using the shifted bare mass 
\cref{eq:hatm}
\begin{equation}
  \hat m = m_q + N_f\frac{g^2a}{8}\,.
\end{equation}

\subsection{Operator Improvement}

As discussed in Ref.~\cite{Steffens:2026sym}, also operators $O$ can be
written in the Symanzik framework as
\begin{equation}
  O = Z_O\left(O_0 + \sum_{k,i} a^k\, d_{k,i}\, O_{k,i}\right)\,.
\end{equation}
For operators with definite $\tShift$- and CPT-parity the arguments
from above carry through without modification, which means that using
the shifted bare mass $\hat m$, $O(a)$ artefacts are absent in those
operators, including mass dependent $O(a)$ terms. It also excludes
mixing with lower dimensional operators with odd powers of $a$. For
instance, for the staggered condensate $\Sigma$ mixing with terms
$1/a$ or $ag^2$ times the identity is forbidden. Not 
forbidden is mixing with a term $\hat m$ times the identity with
$k=0$, which leads to the known $\hat m\ln(\hat m a)$ ultraviolet
divergence, which needs to be subtracted.

Operators $O(x)$ must be reflection-symmetric about
$x$ in order to have a definite CPT-parity. The local condensate, for
instance, should be defined as~\cite{Okuda:2022hsq}
\begin{equation}
  \frac{1}{2}(-1)^n\left( \chi_n^\dagger\chi^{~}_n - \chi_{n+1}^\dagger\chi^{~}_{n+1}\right)\,.
\end{equation}

Together, the two previous subsections explain the observation made in
Ref.~\cite{Dempsey:2022nys} that using $\hat m$ greatly reduces
cut-off effects.

\subsection{Observables}
\label{sec:observables}
We investigate the improvement by computing the continuum limits of three quantities:
the mass gap $M_1=E_1-E_0$ between the vacuum $|0\rangle$ and the lowest
zero-momentum excitation $|1\rangle$, the condensate and the decay constant of
$|1\rangle$.
The latter two can be written in terms of operators which are derivatives of $H$
(with $c_0=1$)
\begin{equation}
  \label{eq:derivops}
  \Sigma = \frac{\partial H}{\partial \hat m}\,,\qquad
  \Phi_\theta \equiv a\sum_n\left(L_n+\frac{\theta}{2\pi}\right)
  = \frac{2\pi}{g^2}\,\frac{\partial H}{\partial\theta}\,,
\end{equation}
where $\Sigma$ is the staggered condensate and $\Phi_\theta$ is the operator whose matrix
element between the vacuum and this excitation gives the decay constant. In the continuum,
$\Phi_\theta\to g^{-2}\int\mathrm{d}x\,\mathcal E$, the spatial integral over the electric field.

By differentiating \cref{eq:spurious} we obtain
\begin{equation}
  \Shift\,\Sigma\,\Shift^{-1} = -\Sigma\,,\qquad
  \Shift\,\Phi_\theta\,\Shift^{-1} = \Phi_{\theta+\pi}\,.
\end{equation}
Further, since $H$ is CPT invariant, so are its derivatives.
Since this matches the signs of their continuum counterparts $\bar\psi\psi$ and $\mathcal E$ in \cref{tab:blocks},
both fulfil \cref{eq:chi}. The argument of the previous subsections excluding $O(a)$ artefacts in both quantities then follows analogously.

Since $\Sigma$ mixes with $\hat{m}$ times the identity, $\langle\Sigma\rangle=\langle0|\Sigma|0\rangle$ contains a divergence $\propto\hat m\ln(\hat m a)$, which we must additionally subtract.
To do this we subtract the condensate of free staggered fermions in the infinite-volume limit at the
same mass and lattice spacing~\cite{Banuls:2016lkq},
\begin{equation}
  \label{eq:sigmasub}
  \begin{split}
    \Sigma_\mathrm{sub} &= \frac{\langle\Sigma\rangle}{L} -
    \Sigma_\mathrm{free}(\hat m,a)\,,\\
    \Sigma_\mathrm{free}(m,a) &= -\frac{m}{\pi}\int_0^{\pi/2}
    \frac{\mathrm{d}\varphi}{\sqrt{(ma)^2+\sin^2\varphi}}\,.
  \end{split}
\end{equation}

For small $ma$,
\begin{equation}
  \label{eq:sigmafree_exp}
  \begin{split}
    \Sigma_\mathrm{free}(m,a) = -\frac{m}{\pi}\bigg[&\ln\frac{4}{ma}
    + \frac{(ma)^2}{4}\Big(1-\ln\frac{4}{ma}\Big)\\
    &+ O\big((ma)^4\ln(ma)\big)\bigg]\,,
  \end{split}
\end{equation}
which contains only even powers of $a$ apart from the logarithm, so
the subtraction introduces no $O(a)$ term. 

From the commutation relation \cref{eq:commutator} one can derive
\begin{equation}
  \dot L_n = -\frac{1}{2a}K_n\,,
\end{equation}
and, thus,
\begin{equation}
  \dot\Phi_\theta = -\frac{1}{2} Q_5^\mathrm{lat}
\end{equation}
represents Ampère's law. Then,
\begin{equation}
  \langle 0|Q_5^\mathrm{lat}|1\rangle = 2i(E_1-E_0)\mathcal M
\end{equation}
with $\mathcal M=\langle0|\Phi_\theta|1\rangle$, and on a
ring of length $L$ we have
\begin{equation}
  \label{eq:fdef}
  f = \sqrt{\frac{2M_1}{L}}\;|\mathcal M|\,,
\end{equation}
which is improved because $M_1$ and $|\mathcal M|$ both are. In
relativistic normalisation, $p^\mu f = \langle 0|A^\mu|\pi(p)\rangle$,
and to get an idea of the order of magnitude, one has
$f=1/\sqrt{\pi}\approx 0.564$ for free massless bosons.

\subsection{Open Boundary Conditions}

The argument for $O(a)$ improvement relies on the use of periodic
boundary conditions such that $\tShift$ represents a spurionic
symmetry. This is no longer the case when open boundary conditions are
used, because the one-site shift symmetry, or more generally
translational invariance is broken. However, in the bulk, far enough
away from the boundary, the arguments still apply locally.

In the Symanzik Hamiltonian one has to add so-called boundary terms to
account for the new boundary conditions. They will be localised at
the boundaries, and thus have mass dimension $1+k$ at order $a^k$.

There is a relatively simple way to remove these boundary terms, at
least approximately: with 
open boundary conditions in one spatial dimension, all gauge links can
be eliminated using Gauss' law, leaving one with an open chain for the
$\chi_n$ plus charges $Q_n$. Such an open chain has eigenfunctions
\begin{equation}
 \propto\ \sin\left(\frac{\pi\,j\,(n+1)}{N+1}\right)
\end{equation}
vanishing at $n=-1$ and $n=N$, which exist only virtually and are a
distance $(N+1)a$ apart. The corresponding low lying energy levels
read with $j=N/2+l$
\begin{equation}
  \epsilon_l\approx -\frac{\pi(l-1/2)}{(N+1)a}\,,
\end{equation}
which corresponds to the spectrum of a massless Dirac fermion on an
interval of length $(N+1)a$. This motivates to keep $(N+1)ag$ fixed
towards the continuum limit instead of $Nag$. This result stays
unchanged for any mass at tree-level. Moreover, after applying Gauss'
law the gauge part depends only on charge separations and a constant,
not on the (effective) length. Interactions can shift the value of the
effective length by $O(g^2a^3)$ effects. However, we did not prove
here that interactions cannot generate a dimension-1 boundary operator.

\section{Numerical Methods}
\label{sec:numerics}

To test the predicted $O(a)$ improvement we take the continuum limit of the mass gap $M_1$ at fixed
physical volume with both periodic and open boundary conditions. For the case of
periodic boundary conditions we also compute the condensate and the decay constant
defined in \cref{sec:observables}. We use $m_q/g=0.5$
for the unimproved case and $\hat m/g=0.5$, i.e.\ $m_q/g = 0.5 - ga/8$ (\cref{eq:hatm}), for the improved case. We use $\theta=0$ and repeat the analysis at $\theta=\pi/2$, where
neither $C$ nor $P$ is a symmetry.

\subsection{Continuum limit at fixed volume}

The continuum limit is taken by fixing the physical size of the system at $Lg=7$.
An infinite-volume extrapolation would have to be performed to obtain physical results
but is not necessary to study $O(a)$ improvement.

\paragraph{Periodic boundary conditions (PBC).} This is the setting investigated in the
previous sections. The lattice spacing is $a=L/N$. Gauss' law
determines all electric fields up to one global constant, which we take to be the field $L_N$ on the closing link: $L_n = L_N + \sum_{k\le n} Q_k$.
We truncate this degree of freedom to $|L_N|\leq 3$\footnote{Technically, ED truncates every link, $\max_n|L_n|\leq 3$. However, this does not seem to make any difference, indicating that the truncation is well converged in either case.}.
Due to the Jordan--Wigner transformation the hopping term across
the closing link carries the sign $(-1)^{N/2-1}$ in the charge-neutral
sector. We therefore impose $N\equiv 2\pmod 4$, such that the sign is $+1$ and thus
the Hamiltonian is invariant under translations by
two sites without additional signs. We use $N=14,18,\ldots,38$, i.e.\ $ga=0.50\ldots0.18$.

\paragraph{Open boundary conditions (OBC).} Even though translation symmetry is broken
in this case, we still simulate it, as it is numerically much easier for most tensor network
methods. As mentioned above, Gauss' law eliminates all electric fields in this case.
Following the arguments from the previous sections, we hold $L=(N+1)a$
fixed, use $N=12,14,\ldots,40$ and $N=44,48,52,56,64,72,80$, i.e.\
$ga=0.54\ldots0.086$.

\subsection{Methods}

We compute the two lowest energy levels $E_0$ and $E_1$ and the gap
$M_1$ defined in \cref{sec:observables}, which in the continuum limit corresponds to
the vector meson mass at $\theta=0$. At $\theta=\pi/2$, where $C$ is broken, it is the
mass of the lowest zero-momentum excitation.
With PBC we also compute $\langle\Sigma\rangle$ and $\mathcal M=\langle0|\Phi_\theta|1\rangle$, \cref{eq:derivops}, and thereby
$\Sigma_\mathrm{sub}$ and $f$, \cref{eq:sigmasub,eq:fdef}.

\paragraph{Exact diagonalisation.} For $N\le22$ (PBC) and $N\le20$
(OBC) we diagonalise the sparse Hamiltonian
in the gauge-invariant, charge-neutral basis. On the ring we project
onto the zero-momentum sector. $\Sigma$ and $\Phi_\theta$ are diagonal in the occupation and
electric-field basis and can be applied directly.

\paragraph{DMRG.} For larger $N$ we use the density matrix
renormalisation group (DMRG) as implemented in ITensor~\cite{itensor}, with the $U(1)$ charge conserved, a bond dimension chosen
dynamically from a truncation cutoff of $10^{-12}$, and $30$
sweeps with a decreasing noise term. The first excited
state is obtained as the lowest state orthogonal to the vacuum.
With PBC this is the zero-momentum meson. We check this using
the translation by one two-site cell, $T_2 = e^{-2iaP}$, where $P$ is the
lattice momentum: $1-\mathrm{Re}\langle T_2\rangle =
2\langle\sin^2(aP)\rangle < 10^{-8}$.
With OBC, since $T_2$ is no longer a symmetry, we check that the overlap with the vacuum is below
$2\times10^{-9}$ and that the energy variance of the excited state
is below $7\times10^{-8}\,g^2$ instead.
We obtain $\langle\Sigma\rangle$ and $\mathcal M$ using $[H(m_q+\delta)-H(m_q-\delta)]/(2\delta)=\Sigma$ and
$(2\pi/g^2)[H(\theta+\delta)-H(\theta-\delta)]/(2\delta)=\Phi_\theta$ in terms of the matrix-product operator of $H$. Since $H$ is linear in $m_q$ and quadratic in $\theta$, these symmetric differences are exact for
any $\delta$.

\paragraph{Cross-checks.} At $N=14,18,22$ (PBC) and $N=14,16,18,20$
(OBC), ED and DMRG agree for $M_1/g$ to $4\times10^{-10}$ with PBC and to
$4\times10^{-11}$ with OBC. For $f$ and $\Sigma_\mathrm{sub}/g$ (PBC)
they agree to $5\times10^{-8}$ and $2\times10^{-10}$, respectively.

\paragraph{Fits.} For each observable we perform a simultaneous fit to the
combined improved and unimproved data using
\begin{equation}
  \label{eq:fits}
  \begin{split}
    O_\mathrm{unimpr} &= c + c_1 x + c_2 x^2 + c_3 x^3\,,\\
    O_\mathrm{impr} &= c + \hat c_2 x^2 + \hat c_4 x^4\,,
  \end{split}
\end{equation}
where $x=ga$.
For the unimproved condensate the subtraction leaves one with
$\Sigma_\mathrm{free}(\hat m,a)-\Sigma_\mathrm{free}(m_q,a) = (g/8\pi)\,x\ln x+O(a)$.
We, therefore, use $c_{1L}\,x\ln x$ instead of $c_3x^3$.
We would then expect $c_{1L}=1/(8\pi)\approx 0.04$.
Since our data have no statistical uncertainty, single fit
uncertainties are estimated by fixing $\chi^2_{\text{red}}=1$ and do
not include the systematic uncertainties of the ansatz.
To estimate the latter we perform an ensemble of combined fits
that varies the ansatz and fit range. For the unimproved data we optionally extend
the ansatz by $c_4x^4$ ($\Sigma_\mathrm{sub}$: $c_3x^3$). For the improved data we optionally add
$\hat c_6x^6$ ($\Sigma_\mathrm{sub}$: or $\hat c_{2L}x^2\ln x$). Each
fit uses either data from all spacing values, $ga\le0.40$
or $ga\le0.34$, excluding fits in which a data set would have no degree of freedom left. This results in 10 fits for $M_1$ and $f$
with PBC, 12 for $M_1$ with OBC, and 15 for $\Sigma_\mathrm{sub}$. The quoted continuum value is $c$ from the fit
of \cref{eq:fits} to the full range of lattice spacings. The systematic uncertainty, quoted
as the second error, is the largest deviation of any fit in the ensemble
from the quoted value.
For a direct test of $O(a)$ improvement, we also fit
to the improved data alone with a linear term added as follows,
\begin{equation}
  \label{eq:linfit}
  O_\mathrm{impr} = c + \hat c_1 x + \hat c_2 x^2 + \hat c_4 x^4\,.
\end{equation}
To obtain systematic uncertainties we again perform an ensemble of fits by optionally adding
$\hat c_3x^3$ or $\hat c_6x^6$, or replacing $\hat c_4x^4$ by $\hat c_3x^3$.
For $\Sigma_\mathrm{sub}$ we also optionally add $\hat
c_{2L}x^2\ln x$. The fit ranges are as in the previous ensemble.
This results in 10 fits for $M_1$ and $f$ with PBC, and 12 for $M_1$ with OBC and for
$\Sigma_\mathrm{sub}$.
All data points are listed in \cref{tab:pbc,tab:obc} and
the best fit parameter values in \cref{tab:fits}.

\section{Numerical Results}
\label{sec:results}

\begin{figure}[t]
  \centering
  \includegraphics[width=\columnwidth]{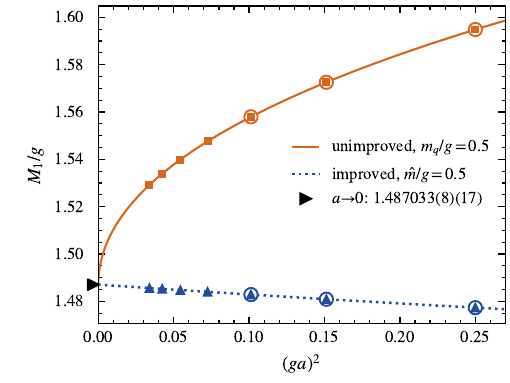}
  \caption{Vector meson mass $M_1/g$ using periodic boundary conditions (PBC) as a function of
    $(ga)^2$ at fixed $Lg=7$, $\theta=0$, for the
    unimproved ($m_q/g=0.5$) and the improved ($\hat m/g=0.5$)
    mass. Open circles: ED, filled squares (unimproved) and triangles
    (improved): DMRG. Combined fit, \cref{eq:fits}: solid line (unimproved) and dotted line
    (improved); black triangle: the common extrapolated value $a\to0$,
    given in the legend with its fit and systematic uncertainty.}
  \label{fig:ring}
\end{figure}

\begin{figure}[t]
  \centering
  \includegraphics[width=\columnwidth]{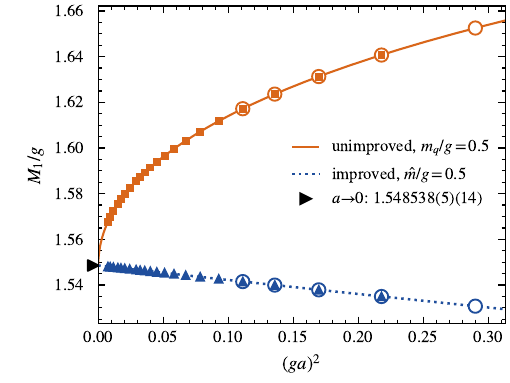}
  \caption{Vector meson mass $M_1/g$ using open boundary conditions (OBC) as a function of
    $(ga)^2$ at fixed $(N+1)ag=7$, $\theta=0$, for the
    unimproved ($m_q/g=0.5$) and the improved ($\hat m/g=0.5$)
    mass. Open circles: ED, filled squares (unimproved) and triangles
    (improved): DMRG. Combined fit, \cref{eq:fits}: solid line (unimproved) and dotted line
    (improved); black triangle: the common extrapolated value $a\to0$,
    given in the legend with its fit and systematic uncertainty.}
  \label{fig:obc}
\end{figure}

\begin{figure}[t]
  \centering
  \includegraphics[width=\columnwidth]{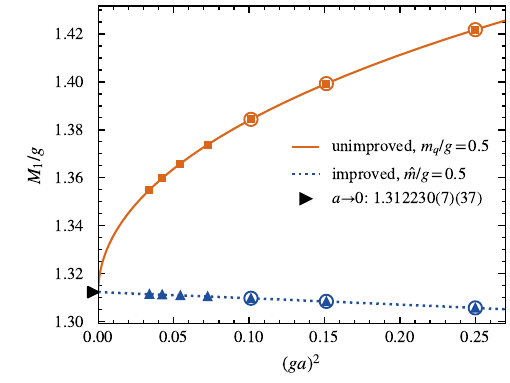}
  \caption{Gap $M_1/g$ using periodic boundary conditions (PBC) as a function of
    $(ga)^2$ at fixed $Lg=7$, $\theta=\pi/2$, for the
    unimproved ($m_q/g=0.5$) and the improved ($\hat m/g=0.5$)
    mass. Open circles: ED, filled squares (unimproved) and triangles
    (improved): DMRG. Combined fit, \cref{eq:fits}: solid line (unimproved) and dotted line
    (improved); black triangle: the common extrapolated value $a\to0$,
    given in the legend with its fit and systematic uncertainty.}
  \label{fig:ring_theta}
\end{figure}

\begin{figure}[t]
  \centering
  \includegraphics[width=\columnwidth]{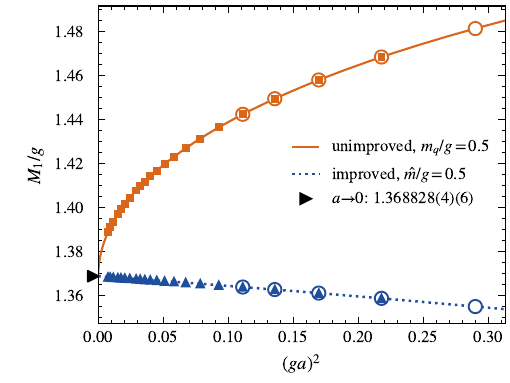}
  \caption{Gap $M_1/g$ using open boundary conditions (OBC) as a function of
    $(ga)^2$ at fixed $(N+1)ag=7$, $\theta=\pi/2$, for the
    unimproved ($m_q/g=0.5$) and the improved ($\hat m/g=0.5$)
    mass. Open circles: ED, filled squares (unimproved) and triangles
    (improved): DMRG. Combined fit, \cref{eq:fits}: solid line (unimproved) and dotted line
    (improved); black triangle: the common extrapolated value $a\to0$,
    given in the legend with its fit and systematic uncertainty.}
  \label{fig:obc_theta}
\end{figure}

\begin{figure}[t]
  \centering
  \includegraphics[width=\columnwidth]{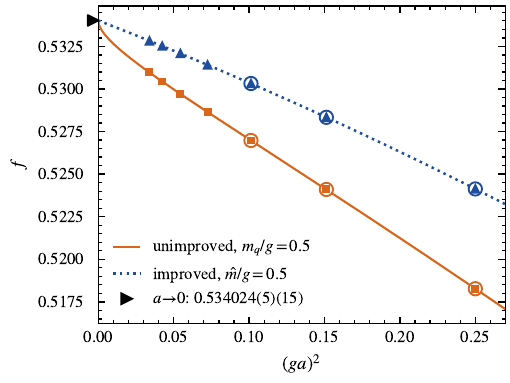}
  \caption{Decay constant $f$, \cref{eq:fdef}, using periodic boundary conditions (PBC) as a function of
    $(ga)^2$ at fixed $Lg=7$, $\theta=0$, for the
    unimproved ($m_q/g=0.5$) and the improved ($\hat m/g=0.5$)
    mass. Open circles: ED, filled squares (unimproved) and triangles
    (improved): DMRG. Combined fit, \cref{eq:fits}: solid line (unimproved) and dotted line
    (improved); black triangle: the common extrapolated value $a\to0$,
    given in the legend with its fit and systematic uncertainty.}
  \label{fig:f}
\end{figure}

\begin{figure}[t]
  \centering
  \includegraphics[width=\columnwidth]{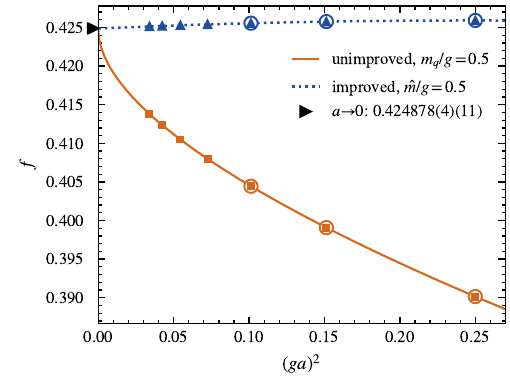}
  \caption{Decay constant $f$ using periodic boundary conditions (PBC) as a function of
    $(ga)^2$ at fixed $Lg=7$, $\theta=\pi/2$, for the
    unimproved ($m_q/g=0.5$) and the improved ($\hat m/g=0.5$)
    mass. Open circles: ED, filled squares (unimproved) and triangles
    (improved): DMRG. Combined fit, \cref{eq:fits}: solid line (unimproved) and dotted line
    (improved); black triangle: the common extrapolated value $a\to0$,
    given in the legend with its fit and systematic uncertainty.}
  \label{fig:f_theta}
\end{figure}

\begin{figure}[t]
  \centering
  \includegraphics[width=\columnwidth]{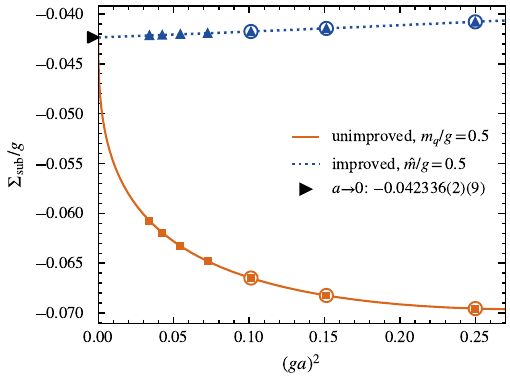}
  \caption{Subtracted condensate $\Sigma_\mathrm{sub}/g$, \cref{eq:sigmasub}, using periodic boundary conditions (PBC) as a function of
    $(ga)^2$ at fixed $Lg=7$, $\theta=0$, for the
    unimproved ($m_q/g=0.5$) and the improved ($\hat m/g=0.5$)
    mass. Open circles: ED, filled squares (unimproved) and triangles
    (improved): DMRG. Combined fit, \cref{eq:fits}: solid line (unimproved) and dotted line
    (improved); black triangle: the common extrapolated value $a\to0$,
    given in the legend with its fit and systematic uncertainty.}
  \label{fig:cond}
\end{figure}

\begin{figure}[t]
  \centering
  \includegraphics[width=\columnwidth]{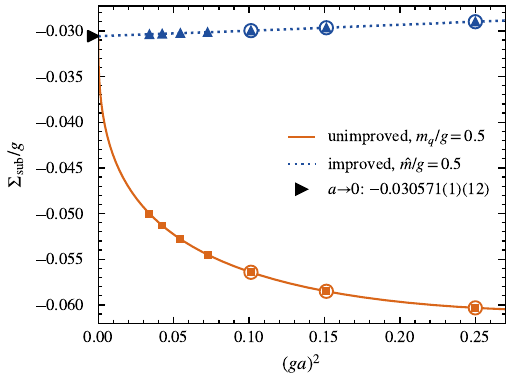}
  \caption{Subtracted condensate $\Sigma_\mathrm{sub}/g$ using periodic boundary conditions (PBC) as a function of
    $(ga)^2$ at fixed $Lg=7$, $\theta=\pi/2$, for the
    unimproved ($m_q/g=0.5$) and the improved ($\hat m/g=0.5$)
    mass. Open circles: ED, filled squares (unimproved) and triangles
    (improved): DMRG. Combined fit, \cref{eq:fits}: solid line (unimproved) and dotted line
    (improved); black triangle: the common extrapolated value $a\to0$,
    given in the legend with its fit and systematic uncertainty.}
  \label{fig:cond_theta}
\end{figure}

In all the figures we use squares as symbols for results from
unimproved simulations, and triangles for data from improved
ones. Circles indicate results from exact diagonalisation.
Solid (dotted) lines represent the best fit curve from the
combined fit to the data for unimproved (improved) results.
The black sideways triangle points to the continuum value of the
combined fit. In all plots the corresponding observables are plotted
as a function of $(ga)^2$. 

\Cref{fig:ring,fig:obc} show $M_1/g$ using PBC/OBC at $\theta=0$,
\cref{fig:ring_theta,fig:obc_theta} the same at $\theta=\pi/2$, plotted against $(ga)^2$. Plotted this
way, a lattice artefact of $O(a^2)$ is a straight line while
an $O(a)$ artefact results in a square-root shaped function.

All four figures show a straight line for the improved mass,
indicating an $O(a^2)$ artefact and thus $O(a)$ improvement. 

This holds with OBC, despite translation not being a symmetry. It also
holds at $\theta=\pi/2$, as predicted for PBC by \cref{eq:SH}, which
holds for all $\theta$. Note that simulations with OBC are
significantly less ressource intensive, which is why the dependence on
$(ga)^2$ can be mapped out with extremely high confidence.

\Cref{fig:f,fig:f_theta} show $f$ and \cref{fig:cond,fig:cond_theta}
$\Sigma_\mathrm{sub}$ with PBC at the two $\theta$-values, respectively. 
In all four cases the improved data are described well by only even
powers of $ga$, thus supporting the theoretical prediction of $O(a)$
improvement. The continuum value at $\theta=0$ for the condensate
$\Sigma_\mathrm{sub}=0.042336(2)(9)$ compares reasonably well to the
value e.g. from Ref.~\cite{Banuls:2016lkq}, keeping in mind that in
Ref.~\cite{Banuls:2016lkq} the infinite volume limit has been taken.

It is noteworthy that for $f$ the size of lattice artefacts depends
strongly on the value of $\theta$. For $\theta=\pi/2$, see
\cref{fig:f_theta}, the $O(a)$ improvement and the
difference in scaling is clearly visible, less so for $\theta=0$
in \cref{fig:f}. Compared to the free boson value of $f\approx0.564$,
the continuum values of $f$ for both $\theta=0$ and $\theta=\pi/2$ are
slightly lower but of similar order, 

Fitting to the improved data including a linear term,
\cref{eq:linfit}, is again consistent with $O(a)$ improvement
(\cref{tab:linfit}): 
while $\hat c_1$ (the coefficient for the linear term for the improved
data only) is, despite having a tiny modulus, never compatible with
$0$ within its fit uncertainty, it is always compatible with $0$ 
within its systematic uncertainty. It is also significantly smaller
(usually by more than two orders of magnitude) than the $c_1$ of the
corresponding unimproved data in the combined fit.

\section{Conclusion}

In this short paper, we have shown that Hamiltonian simulations of the
Schwinger model with staggered fermions and periodic boundary conditions
are $O(a)$ improved at any value of $\theta$, if the shifted bare
quark mass 
\begin{equation}
  \hat m = m_q + N_f\frac{g^2a}{8}
\end{equation}
is adopted, instead of $m_q$ directly. This result follows from the results of
Refs.~\cite{Dempsey:2022nys,Catterall:2025sym} and the construction of
the Symanzik effective
Hamiltonian~\cite{Steffens:2026sym,Urbach:2026tm}. $O(a)$ improvement
works also for operators with definite $\tShift$- and CPT-parities.
We have verified that this improvement works in practice with DMRG
simulations comparing both ways to define the bare quark mass.

We have also argued that with open boundary conditions this
improvement mechanism should still be valid in the bulk, while the
breaking of $O(a)$ improvement by boundary terms can be greatly
reduced by using an effective length of $(N+1)a$ along the
line of constant physics towards the continuum limit. Also this claim is
strongly supported by our numerical experiments. It is also supported
for $N_f=2$ 
for instance by the results presented in Ref.~\cite{Barata:2026ywa},
which became available shortly before this paper was finished.

Finally, in the Lagrangian formalism, $O(a)$ improvement has been
shown for staggered fermions in
Refs.~\cite{Sharpe:1993ng,Sharpe:1994dc,Luo:1996vt}. It is likely that
these results carry over to the Hamiltonian formalism. It is, however,
left for future work.

\begin{acknowledgments}
  We thank Simon Catterall for a useful discussion on this topic. We
  thank Adrien Florio for providing a code that served as the basis
  for our simulation code. Claude Opus 5.5 has been used for
  calculations, literature search, and consistency checks.
  
  This project was funded by the Deutsche Forschungsgemeinschaft (DFG,
  German Research Foundation) as a project in the CRC 1639 NuMeriQS --
  project no.\ 511713970, and under Germany’s Excellence Strategy –
  EXC 3107 – Project-ID 533766364 in the Color-meets-flavor cluster of
  excellence. 

\end{acknowledgments}

\clearpage
\appendix
\onecolumngrid

\section{Data}
\label{app:tables}

\begin{table}[H]
  \caption{All PBC data of
    \cref{fig:ring,fig:ring_theta,fig:f,fig:f_theta,fig:cond,fig:cond_theta}
    at $Lg=7$, for the unimproved ($m_q/g=0.5$) and the improved
    ($\hat m/g=0.5$) mass. All values are from DMRG; ED at $N=14,18,22$
    agrees within the bounds given in \cref{sec:numerics}. Last row of
    each block: the common continuum value $c$ of the combined fit,
    \cref{eq:fits}, with the fit uncertainty and, as second error, the systematic uncertainty from the ensemble of fits described in \cref{sec:numerics}.}
  \label{tab:pbc}
  \centering
  \small
\begin{tabular}{rr cc cc cc}
\hline\hline
 & & \multicolumn{2}{c}{$M_1/g$} & \multicolumn{2}{c}{$f$} & \multicolumn{2}{c}{$\Sigma_\mathrm{sub}/g$}\\
$N$ & $ga$ & unimpr. & impr. & unimpr. & impr. & unimpr. & impr.\\
\hline
\multicolumn{8}{c}{$\theta=0$}\\
\hline
14 & 0.5000 & 1.59482739 & 1.47731468 & 0.5182714 & 0.5241313 & $-$0.06956575 & $-$0.04077996\\
18 & 0.3889 & 1.57255395 & 1.48087727 & 0.5241000 & 0.5283366 & $-$0.06825275 & $-$0.04143906\\
22 & 0.3182 & 1.55794751 & 1.48282307 & 0.5269759 & 0.5303219 & $-$0.06650158 & $-$0.04175195\\
26 & 0.2692 & 1.54760357 & 1.48398148 & 0.5286400 & 0.5314163 & $-$0.06480728 & $-$0.04192450\\
30 & 0.2333 & 1.53989078 & 1.48472254 & 0.5297070 & 0.5320844 & $-$0.06328167 & $-$0.04202979\\
34 & 0.2059 & 1.53391841 & 1.48522400 & 0.5304414 & 0.5325228 & $-$0.06193484 & $-$0.04209884\\
38 & 0.1842 & 1.52915736 & 1.48557867 & 0.5309739 & 0.5328261 & $-$0.06074983 & $-$0.04214661\\
$a\to0$ & & \multicolumn{2}{c}{1.487033(8)(17)} & \multicolumn{2}{c}{0.534024(5)(15)} & \multicolumn{2}{c}{$-$0.042336(2)(9)}\\
\hline
\multicolumn{8}{c}{$\theta=\pi/2$}\\
\hline
14 & 0.5000 & 1.42182418 & 1.30564729 & 0.3901503 & 0.4259142 & $-$0.06032395 & $-$0.02899277\\
18 & 0.3889 & 1.39930418 & 1.30836612 & 0.3990794 & 0.4257683 & $-$0.05851020 & $-$0.02965307\\
22 & 0.3182 & 1.38437462 & 1.30967351 & 0.4044404 & 0.4255604 & $-$0.05642724 & $-$0.02997072\\
26 & 0.2692 & 1.37379027 & 1.31041185 & 0.4079858 & 0.4254024 & $-$0.05449529 & $-$0.03014700\\
30 & 0.2333 & 1.36590535 & 1.31087228 & 0.4104953 & 0.4252896 & $-$0.05279074 & $-$0.03025492\\
34 & 0.2059 & 1.35980744 & 1.31117961 & 0.4123616 & 0.4252086 & $-$0.05130424 & $-$0.03032583\\
38 & 0.1842 & 1.35495227 & 1.31139529 & 0.4138025 & 0.4251491 & $-$0.05000714 & $-$0.03037495\\
$a\to0$ & & \multicolumn{2}{c}{1.312230(7)(37)} & \multicolumn{2}{c}{0.424878(4)(11)} & \multicolumn{2}{c}{$-$0.030571(1)(12)}\\
\hline\hline
\end{tabular}
\end{table}

\begin{table}[H]
  \caption{All OBC data of \cref{fig:obc,fig:obc_theta}: $M_1/g$ at
    $(N+1)ag=7$ for the unimproved ($m_q/g=0.5$) and the improved
    ($\hat m/g=0.5$) mass. $N\le20$: ED, $N\ge22$: DMRG. Last row: the
    common continuum value $c$ of the combined fit, \cref{eq:fits}, with the fit uncertainty and, as second error, the systematic uncertainty from the ensemble of fits described in \cref{sec:numerics}.}
  \label{tab:obc}
  \centering
  \small
\begin{tabular}{rr cc cc}
\hline\hline
 & & \multicolumn{2}{c}{$\theta=0$} & \multicolumn{2}{c}{$\theta=\pi/2$}\\
$N$ & $ga$ & unimpr. & impr. & unimpr. & impr.\\
\hline
12 & 0.5385 & 1.65251947 & 1.53072392 & 1.48130642 & 1.35506578\\
14 & 0.4667 & 1.64068957 & 1.53495451 & 1.46839422 & 1.35879601\\
16 & 0.4118 & 1.63127216 & 1.53787009 & 1.45796877 & 1.36117115\\
18 & 0.3684 & 1.62358564 & 1.53995053 & 1.44943913 & 1.36278275\\
20 & 0.3333 & 1.61719248 & 1.54148192 & 1.44235760 & 1.36392918\\
22 & 0.3043 & 1.61179308 & 1.54263976 & 1.43639646 & 1.36477508\\
24 & 0.2800 & 1.60717394 & 1.54353548 & 1.43131551 & 1.36541773\\
26 & 0.2593 & 1.60317846 & 1.54424221 & 1.42693657 & 1.36591779\\
28 & 0.2414 & 1.59968912 & 1.54480938 & 1.42312550 & 1.36631474\\
30 & 0.2258 & 1.59661605 & 1.54527133 & 1.41977975 & 1.36663523\\
32 & 0.2121 & 1.59388934 & 1.54565251 & 1.41681973 & 1.36689779\\
34 & 0.2000 & 1.59145386 & 1.54597066 & 1.41418285 & 1.36711563\\
36 & 0.1892 & 1.58926551 & 1.54623892 & 1.41181926 & 1.36729839\\
38 & 0.1795 & 1.58728864 & 1.54646718 & 1.40968880 & 1.36745324\\
40 & 0.1707 & 1.58549412 & 1.54666302 & 1.40775873 & 1.36758559\\
44 & 0.1556 & 1.58236001 & 1.54697955 & 1.40439683 & 1.36779857\\
48 & 0.1429 & 1.57971463 & 1.54722200 & 1.40156804 & 1.36796090\\
52 & 0.1321 & 1.57745216 & 1.54741180 & 1.39915516 & 1.36808747\\
56 & 0.1228 & 1.57549523 & 1.54756314 & 1.39707291 & 1.36818807\\
64 & 0.1077 & 1.57228016 & 1.54778645 & 1.39366159 & 1.36833599\\
72 & 0.0959 & 1.56974934 & 1.54794053 & 1.39098467 & 1.36843767\\
80 & 0.0864 & 1.56770553 & 1.54805130 & 1.38882822 & 1.36851056\\
\hline
$a\to0$ & & \multicolumn{2}{c}{1.548538(5)(14)} & \multicolumn{2}{c}{1.368828(4)(6)}\\
\hline\hline
\end{tabular}
\end{table}

\begin{table}[H]
  \caption{Coefficients of the combined fits, \cref{eq:fits}, with
    $x=ga$: unimproved $c+c_1x+c_2x^2+c_3x^3$ ($\Sigma_\mathrm{sub}$:
    $c+c_1x+c_{1L}x\ln x+c_2x^2$), improved $c+\hat c_2x^2+\hat
    c_4x^4$, and the root mean square of the residuals of either data
    set. The second error of $c$ is the systematic
    uncertainty from the ensemble of fits described in
    \cref{sec:numerics}.}
  \label{tab:fits}
  \centering
  \small
\begin{tabular}{lll S[table-format=-1.6(1), group-digits=none]@{}l S[table-format=-1.4, group-digits=none] S[table-format=1.4, group-digits=none] S[table-format=-1.4, group-digits=none] S[table-format=-1.4, group-digits=none] S[table-format=-1.4, group-digits=none] S[table-format=-1.4, group-digits=none] S[table-format=2.1, group-digits=none] S[table-format=1.1, group-digits=none]}
\hline\hline
 & & & & & \multicolumn{4}{c}{unimproved} & \multicolumn{2}{c}{improved} & \multicolumn{2}{c}{rms$\times10^{6}$}\\
obs. & BC & $\theta$ & \multicolumn{2}{c}{$c$} & {$c_1$} & {$c_{1L}$} & {$c_2$} & {$c_3$} & {$\hat c_2$} & {$\hat c_4$} & {unimpr.} & {impr.}\\
\hline
$M_1/g$ & PBC & $0$ & 1.487033(8) & (17) & 0.2375 & {--} & -0.0496 & 0.0118 & -0.0434 & 0.0183 & 6.1 & 1.6\\
$M_1/g$ & PBC & $\pi/2$ & 1.312230(7) & (37) & 0.2384 & {--} & -0.0333 & -0.0101 & -0.0245 & -0.0074 & 3.9 & 4.0\\
$M_1/g$ & OBC & $0$ & 1.548538(5) & (14) & 0.2277 & {--} & -0.0670 & 0.0047 & -0.0648 & 0.0113 & 13.1 & 6.4\\
$M_1/g$ & OBC & $\pi/2$ & 1.368828(4) & (6) & 0.2341 & {--} & -0.0304 & -0.0304 & -0.0420 & -0.0188 & 12.0 & 2.6\\
$f$ & PBC & $0$ & 0.534024(5) & (15) & -0.0108 & {--} & -0.0256 & -0.0316 & -0.0346 & -0.0201 & 3.8 & 1.8\\
$f$ & PBC & $\pi/2$ & 0.424878(4) & (11) & -0.0540 & {--} & -0.0344 & 0.0070 & 0.0085 & -0.0175 & 3.4 & 1.2\\
$\Sigma_\mathrm{sub}/g$ & PBC & $0$ & -0.042336(2) & (9) & -0.0395 & 0.0383 & 0.0231 & {--} & 0.0055 & 0.0030 & 1.1 & 0.5\\
$\Sigma_\mathrm{sub}/g$ & PBC & $\pi/2$ & -0.030571(1) & (12) & -0.0448 & 0.0385 & 0.0240 & {--} & 0.0057 & 0.0025 & 0.6 & 0.6\\
\hline\hline
\end{tabular}
\end{table}

\begin{table}[H]
  \caption{Fits of the improved data alone with a linear term,
    \cref{eq:linfit}:
    coefficients and root mean square of the residuals. Uncertainties at $\chi^2_\mathrm{red}=1$, without
    the systematic uncertainty of the ansatz. The second error of $\hat c_1$
    is this systematic uncertainty, from the ensemble of fits described in
    \cref{sec:numerics}.}
  \label{tab:linfit}
  \centering
  \small
\begin{tabular}{lll S[table-format=-1.6, group-digits=none] S[table-format=-1.5(2), group-digits=none]@{}l S[table-format=-1.4, group-digits=none] S[table-format=-1.4, group-digits=none] S[table-format=1.1, group-digits=none]}
\hline\hline
obs. & BC & $\theta$ & {$c$} & \multicolumn{2}{c}{$\hat c_1$} & {$\hat c_2$} & {$\hat c_4$} & {rms$\times10^{6}$}\\
\hline
$M_1/g$ & PBC & $0$ & 1.486981 & 0.00047(10) & (256) & -0.0446 & 0.0198 & 0.5\\
$M_1/g$ & PBC & $\pi/2$ & 1.312376 & -0.00130(11) & (183) & -0.0214 & -0.0115 & 0.6\\
$M_1/g$ & OBC & $0$ & 1.548497 & 0.00050(6) & (111) & -0.0662 & 0.0136 & 2.8\\
$M_1/g$ & OBC & $\pi/2$ & 1.368834 & -0.00012(3) & (162) & -0.0416 & -0.0195 & 1.2\\
$f$ & PBC & $0$ & 0.533958 & 0.00058(7) & (238) & -0.0359 & -0.0183 & 0.4\\
$f$ & PBC & $\pi/2$ & 0.424923 & -0.00039(4) & (242) & 0.0094 & -0.0187 & 0.2\\
$\Sigma_\mathrm{sub}/g$ & PBC & $0$ & -0.042319 & -0.00016(2) & (71) & 0.0058 & 0.0025 & 0.1\\
$\Sigma_\mathrm{sub}/g$ & PBC & $\pi/2$ & -0.030549 & -0.00020(3) & (87) & 0.0061 & 0.0019 & 0.1\\
\hline\hline
\end{tabular}
\end{table}

\twocolumngrid

\end{document}